\documentclass[reprint,superscriptaddress,prl,twocolumn,floatfix]{revtex4-2}

\usepackage{graphicx}
\usepackage{hyperref}
\usepackage{amssymb}
\usepackage{amsmath}
\usepackage{textcomp}
\usepackage{xcolor}
\allowdisplaybreaks

\definecolor{linkblue}{RGB}{49,49,148}
\hypersetup{linkcolor  = linkblue,citecolor  = linkblue,urlcolor   = linkblue,colorlinks = true,}

\newcommand{\VFM}{V_\mathrm{FM}}
\newcommand{\dd}{\mathrm{d}}

\makeatletter
\renewcommand*{\eqref}[1]{%
  \hyperref[{#1}]{\textup{\tagform@{\ref*{#1}}}}%
}
\makeatother

\begin{document}

\title{Laser-driven excursion through the phase diagram of FeRh: effective pressure transiently shifts transition temperatures}

\author{M.~Mattern}
\email{mattern@mbi-berlin.de}
\affiliation{Max-Born-Institute for Nonlinear Optics and Short Pulse Spectroscopy, 12489 Berlin, Germany}
\affiliation{Department of Physics and Astronomy, Aarhus University, 8000 Aarhus, Denmark}

\author{M.~R\"ossle}
\affiliation{Helmholtz Zentrum Berlin, 12489 Berlin, Germany}

\author{F.~L.~Boariu}
\affiliation{Helmholtz Zentrum Berlin, 12489 Berlin, Germany}

\author{J. A.~Arregi}
\affiliation{CEITEC BUT, Brno University of Technology, 61200 Brno, Czech Republic}

\author{V.~Uhl\'{i}\v{r}}
\affiliation{CEITEC BUT, Brno University of Technology, 61200 Brno, Czech Republic}
\affiliation{Institute of Physical Engineering, Brno University of Technology, 61669 Brno, Czech Republic}

\author{S.~Eisebitt}
\affiliation{Max-Born-Institute for Nonlinear Optics and Short Pulse Spectroscopy, 12489 Berlin, Germany}
\affiliation{Technische Universit\"at Berlin, Institut f\"ur Physik und Astronomie, 10623 Berlin, Germany}

\author{S. E.~Wall}
\affiliation{Department of Physics and Astronomy, Aarhus University, 8000 Aarhus, Denmark}

\author{D.~Schick}
\affiliation{Max-Born-Institute for Nonlinear Optics and Short Pulse Spectroscopy, 12489 Berlin, Germany}

\date{\today} 

\begin{abstract}
Controlling material properties on ultrafast timescales via laser-induced phase transitions is a frontier in condensed matter physics.
Typically, optical laser pulses are considered only as a source of energy.
We show that on picosecond timescales they also exert an effective pressure relative to equilibrium heating: in laterally homogeneously excited thin films, the lattice can expand only out-of-plane, leaving a tetragonally distorted unit cell with a smaller volume.
Using ultrafast x-ray diffraction on 12\,nm-thin FeRh films with and without a thick Pt cap, we find that this pressure elevates the transition temperature by up to 18\,K, tunable by fluence and heterostructure design. Driving the transition on ultrafast timescales thus requires more energy than in thermal equilibrium.
Moreover, the laser-excited film does not evolve solely along the temperature axis of the equilibrium phase diagram, but also along its pressure axis, whose consequences can be mistaken for the emergence of a `hidden' phase.
Since this transient clamping is inherent to ultrafast experiments on thin films, our findings provide a general framework for interpreting ultrafast phase transitions and demonstrate a route to control them via transient strain engineering.

\end{abstract}
\maketitle

Dynamically engineering material properties on ultrafast timescales is a major driving force in modern condensed matter physics~\cite{basov2017,torre2021,merboldt2025,wang2026,wall2018,monti2026,fausti2011}, with the optical creation of metastable `hidden' phases as an ultimate goal~\cite{ichikawa2011,maklar2023,zeng2025,kogar2020,zhang2016,truc2024}.
By definition, such phases do not exist anywhere in the equilibrium phase diagram and host functional properties that are inaccessible via conventional equilibrium pathways.
Identifying such phases requires disentangling the intertwined effects of laser-induced non-equilibria~\cite{basov2017,torre2021,wall2018,fausti2011,truc2024}, spatial inhomogeneities~\cite{monti2026,johnson2024,ahn2022,forst2015}, and mechanical constraints~\cite{johnson2024,zhang2016,park2026,amano2024}.
The latter are usually discussed in terms of propagating strain waves, yet they have a more fundamental, quasi-static consequence.
In typical pump-probe experiments on thin films, the laterally homogeneous excitation of micrometer-sized areas restricts the lattice expansion to the out-of-plane direction for nanoseconds~\cite{mattern2023a,pudell2026}.
A film heated in thermal equilibrium, in contrast, expands in-plane together with its substrate.
Compared with such a film at the same temperature, the laser-excited film therefore lacks this expansion along both in-plane directions.
Although the Poisson effect enhances the out-of-plane expansion, it cannot fully compensate this deficit, leaving a tetragonally distorted unit cell with a smaller volume than in thermal equilibrium.
In addition, the lattice expansion does not rise instantaneously but at the speed of sound~\cite{schick2014,mattern2023a}, so that during the first picoseconds the lattice is compressed even further.
In total, the laser excitation not only raises the temperature but simultaneously distorts the unit cell tetragonally and applies an \emph{effective} pressure associated with its reduced volume.
This pressure has been largely overlooked in the interpretation of laser-induced phase transitions---with notable exceptions~\cite{johnson2024,park2026}---although it should be decisive in correlated materials~\cite{dagotto2005} whose electronic or magnetic order is intimately coupled to the lattice~\cite{wall2018,monti2026,cherifi2014,liu2016,he2010,haeni2004,lee2010}, and in particular for volume-changing transitions~\cite{zhang2016,park2026}.

Accounting for this effective pressure is therefore central to identifying hidden phases: even a thermalized laser-excited film hundreds of picoseconds after laser excitation is driven not only along the temperature axis but also along the pressure axis of the equilibrium phase diagram.
The pressure changes not only the energy required to drive a transition but also the experimental signatures of a phase, such as its spectral~\cite{johnson2024} and vibrational~\cite{arcangeletti2007} fingerprints.
A transition that sets in at an unexpected fluence, or that exhibits signatures different from those of the equilibrium phase at ambient pressure, therefore does not by itself indicate a hidden phase.
Only once the effective pressure is accounted for can such deviations be attributed to genuinely non-equilibrium physics.

Here, we demonstrate and isolate this pressure effect for the prototypical magneto-structural phase transition in FeRh.
Its first-order antiferromagnetic-to-ferromagnetic (AFM-FM) transition near 370\,K~\cite{gray2012,stamm2008,pressacco2021,li2022} is accompanied by a 1\,\% isotropic volume expansion~\cite{zsoldos1967,arregi2020}, so that pressure stabilizes the AFM phase and raises the transition temperature $T_\text{tr}$ by $\partial T_\text{tr}/\partial P \approx 40$\,K\,GPa$^{-1}$~\cite{vinokurova1976}.
Using ultrafast x-ray diffraction (UXRD), we track the laser-induced lattice expansion of a bare 12\,nm-thick FeRh film and of a similar film covered by an optically opaque 31\,nm-thick Pt layer.
Apart from adding heat capacity, the Pt cap serves two purposes central to this work: it selects the recently identified near-equilibrium pathway of the FeRh phase transition, driven by heat diffusion from Pt instead of direct photoexcitation~\cite{mattern2024b,mattern2025}, and it changes the acoustic boundary condition of the nucleating FM domains.
For both samples, the laser-induced transition sets in at markedly higher temperatures than expected from the equilibrium transition temperature.
We describe this elevation with a thermodynamic model based on the generalized Clausius-Clapeyron relation: its fluence-dependent part follows from the transient strain measured by UXRD and known material constants without any free parameter, and the difference between the samples from the transient acoustic confinement of the nucleating domains.

\begin{figure}[t!]
\centering
\includegraphics[width = \columnwidth]{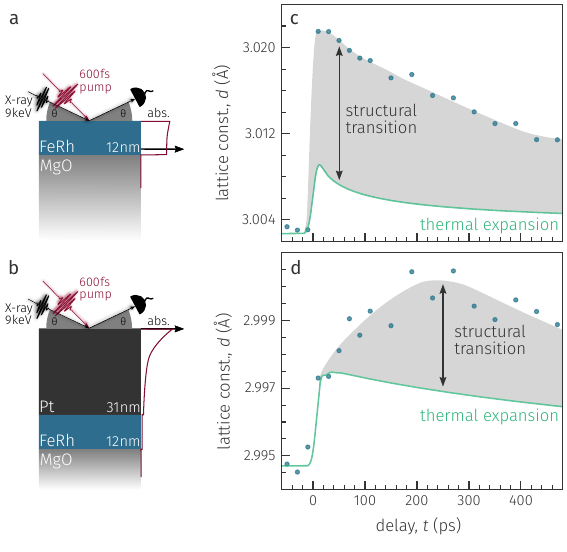}
\caption{\label{fig:fig_1_experiment}\textbf{UXRD on FeRh with and without Pt cap.} (a,b) Sketch of the experiment on the bare film and the film with an optically opaque Pt cap that suppresses direct excitation of FeRh. (c,d) Transient FeRh lattice constant (symbols) after excitation with 10\,mJ\,cm$^{-2}$ at base temperatures $T=290\,\text{K}$ and $370\,\text{K}$, respectively. Green lines: purely thermoelastic response $\Delta d_\mathrm{th}$. The excess expansion $\Delta d_\text{tr}$ is caused by the transition.}
\end{figure}

The UXRD experiments were performed at the XPP@KMC-3 endstation of BESSY~II in the low-$\alpha$ mode (17\,ps time resolution)~\cite{rossle2021} on the samples of our previous study~\cite{mattern2025}: $12\,\text{nm}$-thick FeRh(001) films sputtered onto MgO(001)~\cite{arregi2020}, one of them capped with an optically opaque, $31\,\text{nm}$-thick Pt(111) layer.
The films were excited by 600\,fs p-polarized laser pulses at 104\,kHz and $\approx 30^\circ$ incidence, at 514\,nm for 3\,mJ\,cm$^{-2}$ and, to reach 10\,mJ\,cm$^{-2}$, at 1028\,nm.
Since we calibrate the absorbed energy density directly from the measured thermal expansion, the different pump wavelength does not enter the analysis.
The pump footprint ($1400\times700\,\text{\textmu m}^2$ FWHM) exceeded the x-ray footprint ($420\times150\,\text{\textmu m}^2$) about 15-fold, ensuring laterally homogeneous excitation.
From symmetric $\theta$-$2\theta$ scans of the FeRh(002) reflection with 9\,keV x-ray pulses [Fig.~\ref{fig:fig_1_experiment}(a,b)], recorded with an externally gated area detector, we obtain the average out-of-plane lattice constant $d=4\pi/Q_z$ from the center of mass $Q_z$ of the Bragg peak.

In these ultrathin films, the AFM and FM structural Bragg peaks are not individually resolved.
Hence, we cannot determine the transformed volume fraction $\Delta V_\text{FM}$ from peak intensities as in previous works~\cite{mattern2024a,mattern2026,mariager2012}.
Instead, we decompose the measured lattice change $\Delta d(t)$ into a thermoelastic expansion $\Delta d_\mathrm{th}(t)$ of the heated electrons and phonons and an additional expansion $\Delta d_\text{tr}\propto\Delta V_\text{FM}(t)$ caused by the phase transition~\cite{mattern2024b,mattern2025} [Fig.~\ref{fig:fig_1_experiment}(c,d)].
We compute $\Delta d_\mathrm{th}(t)$ (green lines) from a diffusive two-temperature model and the elastic wave equation~\cite{mattern2023a,schick2021}, with parameters calibrated for these samples~\cite{mattern2025} and convolved with the 17\,ps x-ray pulses.
The excess above this curve in Fig.~\ref{fig:fig_1_experiment}(c,d) is $\Delta d_\text{tr}(t)$.
It rises on the 8\,ps and 50\,ps nucleation timescales of the non-equilibrium and near-equilibrium pathways, driven by direct photoexcitation~\cite{pressacco2021} and by heat diffusion from Pt~\cite{mattern2024b,mattern2025}, respectively, and saturates at $\approx 50$\,ps (bare) and $\approx 250$\,ps (capped).
We therefore evaluate $d$ at these delays, where $\Delta d_\text{tr}$ contains the final transformed volume fraction.

\begin{figure*}[t!]
\centering
\includegraphics[width = \textwidth]{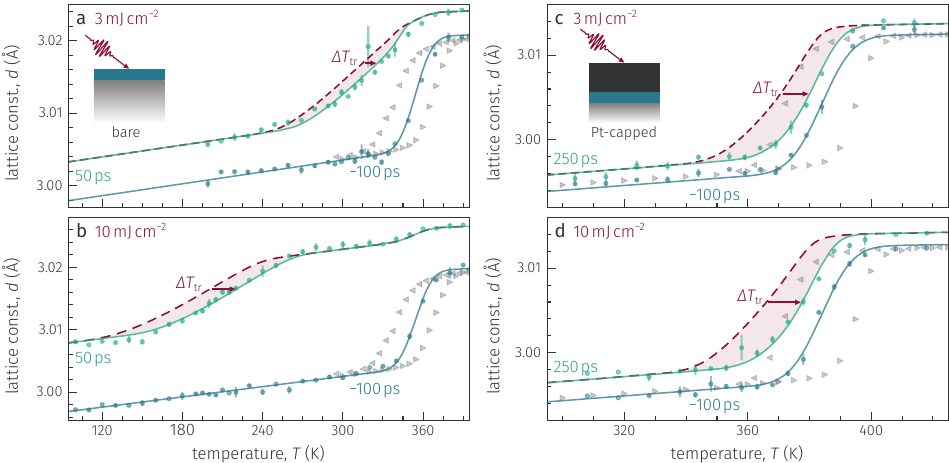}
\caption{\label{fig:fig_2_results} \textbf{Temperature-dependent laser-induced expansion.} Lattice constant of the bare (a,b) and capped (c,d) FeRh film versus base temperature $T$ before excitation (blue) and after completed nucleation (green) for 3\,mJ\,cm$^{-2}$ (a,c) and 10\,mJ\,cm$^{-2}$ (b,d). Gray symbols: heating and cooling branch without laser. Blue lines: Eqs.~\eqref{eq:alpha}--\eqref{eq:VFM}. Red and green lines: Eqs.~\eqref{eq:dd}--\eqref{eq:energy} without ($\Delta T_\text{tr}=0$) and with the elevation of $T_\text{tr}$ of Eq.~\eqref{eq:dTT} summarized in Table~\ref{tab:1}. Error bars: standard error of two consecutive measurements.}
\end{figure*}

Figure~\ref{fig:fig_2_results} shows the lattice constant before excitation (blue) and after completed nucleation (green) versus the base temperature $T$, i.e., the film temperature including the quasi-static laser heating, which we calibrate with the AFM lattice constant as an independent thermometer.
Without laser (gray symbols), the films transform at $T_\text{tr}=368$\,K (bare) and 396\,K (capped) upon heating --- given by the inflection point of the heating branch --- and at 341\,K and 372\,K upon cooling, respectively.
The difference in $T_\text{tr}$ stems from their growth and the Pt cap~\cite{mattern2025}.
The 104\,kHz excitation closes this hysteresis by erasing the thermal scan history, so that the state before excitation transforms at $T_\text{tr}^\mathrm{l}=355$\,K and 384\,K (l: laser on).
Since each pump pulse heats the film from this state, the heating branch $T_\text{tr}$ serves as the equilibrium threshold for the laser-induced transition.

To model these data, we first describe the film in thermal equilibrium with impinging laser. A thin film on a substrate follows the in-plane expansion of the substrate~\cite{mattern2024b,arregi2020}, and its out-of-plane expansion coefficient reads~\cite{mattern2023a,pudell2026,mattern2024b}
\begin{equation}
  \alpha(T) = (1+\chi)\,\alpha_\mathrm{FeRh}(T) - \chi\,\alpha_\mathrm{MgO}(T) ,
  \label{eq:alpha}
\end{equation}
with the expansion coefficient of the MgO substrate $\alpha_\mathrm{MgO}(T)$~\cite{white1966} and the biaxial Poisson ratio $\chi=\frac{2c_{1133}}{c_{3333}}=0.95$.
The expansion coefficient of FeRh $\alpha_\mathrm{FeRh}(T)$ contains the thermal expansion of both phases and the transformation strain $\alpha_\mathrm{phase}$
\begin{equation}
  \alpha_\mathrm{FeRh}(T) = \alpha_\mathrm{AFM}(1-V_\text{FM}) + \alpha_\mathrm{FM} V_\text{FM}
  + \alpha_\mathrm{phase}\,\frac{\partial V_\text{FM}}{\partial T} .
  \label{eq:alphaFeRh}
\end{equation}
We use $\alpha_\mathrm{phase}=3.23\cdot 10^{-3}$, $\alpha_\mathrm{AFM}=9.7\cdot 10^{-6}$\,K$^{-1}$ and $\alpha_\mathrm{FM}=6.0\cdot 10^{-6}$\,K$^{-1}$~\cite{zsoldos1967}.
The FM volume fraction $V_\text{FM}$ accounts for a residual FM phase $V^0_\mathrm{FM}$ at the interfaces~\cite{pressacco2016} and a normal distribution of the local transition temperatures around $T_\text{tr}$ with width $w_\text{tr}$
\begin{equation}
  V_\text{FM}(T,T_\text{tr}) = V^0_\mathrm{FM} + \left(1-V^0_\mathrm{FM}\right)
  \Phi\!\left(\frac{T-T_\text{tr}}{w_\text{tr}}\right) ,
  \label{eq:VFM}
\end{equation}
where $\Phi(x)$ is the cumulative normal distribution.
Integrating Eq.~\eqref{eq:alpha} over temperature, starting from the lattice constant $d_0$ at the lowest measured temperature $T_0$, $d(T)=d_0\big[1+\int_{T_0}^{T}\alpha(T')\,\dd T'\big]$, reproduces the data before excitation (blue lines) with $V^0_\mathrm{FM}=0.18$ and $w_\text{tr}=10$\,K (bare) and $V^0_\mathrm{FM}=0.16$ and $w_\text{tr}=8$\,K (capped).

On ultrafast timescales, however, the transient mechanical constraints suppress any in-plane expansion. The out-of-plane expansion $\Delta d$ for a temperature increase $\Delta T$ therefore follows from integrating Eqs.~\eqref{eq:alpha} and~\eqref{eq:alphaFeRh} for vanishing in-plane expansion of MgO:
\begin{equation}
  \frac{\Delta d}{d} = (1+\chi)\left[\int_{T}^{T+\Delta T}\!\!\alpha_\mathrm{th}\,\dd T'
  + \alpha_\mathrm{phase}\,\Delta\VFM\right] ,
  \label{eq:dd}
\end{equation}
with $\alpha_\mathrm{th}=\alpha_\mathrm{AFM}(1-V_\mathrm{FM})+\alpha_\mathrm{FM}V_\mathrm{FM}$ and the laser-transformed volume fraction $\Delta V_\mathrm{FM}=V_\mathrm{a}-V_\mathrm{b}$.
Here, $V_\mathrm{b}=V_\mathrm{FM}(T,T_\text{tr}^\mathrm{l})$ is the FM fraction before excitation (blue lines), and $V_\mathrm{a}=V_\mathrm{FM}(T+\Delta T,\,T_\text{tr}+\Delta T_\text{tr})$ the fraction after excitation, following from Eq.~\eqref{eq:VFM}.
Note, this implicitly assumes that the heating of the phonon ensemble stabilizes the induced FM phase. This assumption is natural at the probed delays of 50 and 250\,ps, long after electrons, spins and phonons have equilibrated within a few picoseconds~\cite{mattern2025}, so that the FM phase can only persist if it is stable at the common temperature.
The temperature jump $\Delta T$ and $\Delta V_\mathrm{FM}$ follow simultaneously from the energy balance
\begin{equation}
  Q_\mathrm{abs}=\int_{T}^{T+\Delta T}\!\!C(T')\,\mathrm{d}T'
  +Q_\text{tr}\,\Delta V_\mathrm{FM} ,
  \label{eq:energy}
\end{equation}
where $Q_\mathrm{abs}$ is the absorbed energy per FeRh volume and $C=C_\mathrm{FeRh}+(L_\mathrm{Pt}/L_\mathrm{FeRh})\,C_\mathrm{Pt}$ the heat capacity of FeRh~\cite{cooke2012} plus, for the capped film, that of the Pt layer weighted by the thickness ratio $L_\mathrm{Pt}/L_\mathrm{FeRh}$~\cite{arblaster2005}.
We determine $Q_\mathrm{abs}$ for each sample and fluence from the expansion at low $T$, where $V_\mathrm{FM}$ remains at its residual value.
We determine a single latent heat $Q_\text{tr}=2.3\times10^{8}$\,J\,m$^{-3}$ for all datasets from the step-like increase of $d(50\,\mathrm{ps})$ near 355\,K [Fig.~\ref{fig:fig_2_results}(b)].
Once the film is FM before excitation, no absorbed energy is consumed as latent heat, so that it heats the lattice more strongly and the larger thermal expansion compared to lower temperatures (330\,K) is proportional to $Q_\text{tr}$.

The assumption that FeRh evolves only along the temperature axis after laser excitation ($\Delta T_\text{tr}=0$) fails: Eqs.~\eqref{eq:dd}--\eqref{eq:energy} then yield
the red dashed lines in Fig.~\ref{fig:fig_2_results}, which predict the onset of the
laser-induced transition at significantly too low temperatures.
A non-thermal mechanism might be conceivable for the bare film, where direct photoexcitation opens the non-equilibrium pathway~\cite{mattern2025}, but it is implausible for the capped film, where the transition is driven solely by heat diffusion via thermalized electrons and phonons.

\begin{figure}[t!]
\centering
\includegraphics[width = \columnwidth]{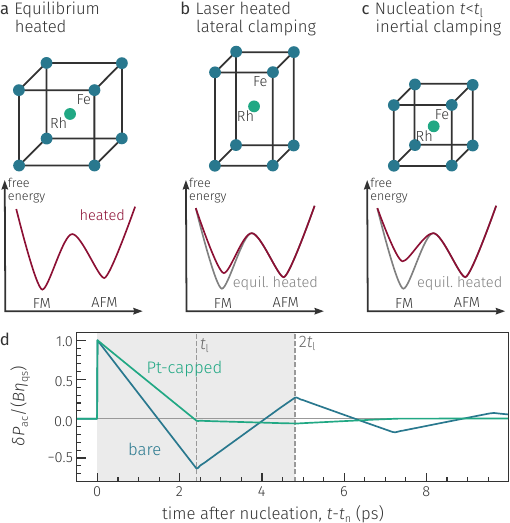}
\caption{\textbf{Transient mechanical constraints and their influence on the phase transition in FeRh.} (a--c) Schematic unit cells and free-energy landscapes at identical phonon temperature, nominally above the equilibrium transition temperature $T_\text{tr}$.
(a) Equilibrium heating: the film follows the heated substrate in-plane.
(b) Laser heating: lateral clamping distorts the unit cell and reduces its volume.
The effective pressure raises the FM minimum.
(c) Freshly nucleated FM domain: before sound has traversed the film, the domain is additionally clamped out-of-plane by inertia.
(d) Transient pressure $\delta P_\mathrm{ac}$ of a domain that transforms at $t=t_\text{n}$ relative to the quasi-static clamped state, normalized to $B\eta_\mathrm{qs}=1.17$\,GPa, from the 1D elastic wave equation for the bare (free surface) and the Pt-capped film.}
\label{fig:3}
\end{figure}

To resolve this puzzle, we have to account for the transient mechanical constraints of the laser excitation.
They raise the FM minimum of the free energy relative to the AFM one and thus elevate the transition temperature via a volume, a shape and an acoustic contribution,
\begin{equation}
  \Delta T_\text{tr} = \underbrace{\frac{\partial T_\text{tr}}{\partial P}\,P_\mathrm{eff}}_{\text{volume}}
  + \underbrace{b\left[(\tau_0+\Delta\tau)^2-\tau_0^2\right]}_{\text{shape}}
  + \underbrace{\Delta T_\mathrm{ac}}_{\text{acoustic}} ,
  \label{eq:dTT}
\end{equation}
which we derive in the following by comparing the laser-excited film with a film heated in thermal equilibrium [Fig.~\ref{fig:3}].
In thermal equilibrium, the Clausius-Clapeyron equation relates $\Delta T_\text{tr}$ to an applied pressure $P$.
Equation~\eqref{eq:alpha} directly yields the corresponding pressure for the laser-excited film.
In contrast to a film heated quasi-statically in thermal equilibrium [Fig.~\ref{fig:3}(a)], the excited film lacks the in-plane strain $\delta\approx\alpha_\mathrm{MgO}\Delta T$ of the heated substrate along both in-plane directions and, hence, also the associated Poisson contraction $\chi\delta$ out-of-plane [Fig.~\ref{fig:3}(b)]. Its volume is therefore smaller by $2\delta-\chi\delta = (2-\chi)\,\delta$, which corresponds to an effective
pressure
\begin{equation}
  P_\mathrm{eff} = B\,(2-\chi)\,\delta ,
  \label{eq:Peff}
\end{equation}
with the bulk modulus $B=(c_{3333}+2c_{1133})/3=186$\,GPa.
In addition, the uniaxial picosecond strain distorts the unit cell tetragonally: the tetragonal distortion $\tau=c/a-1$, which is $\tau_0\approx0.45$\,\% for FeRh films on MgO~\cite{arregi2020} already in equilibrium, increases by $\Delta\tau=(1+\chi)\,\delta$, since the in-plane lattice constant $a$ is reduced by $\delta$ and the out-of-plane one $c$ is enlarged by $\chi\delta$ relative to equilibrium.
Both $P_\mathrm{eff}$ and $\Delta\tau$ raise the FM minimum of the free energy relative to the AFM one [Fig.~\ref{fig:3}(b)], so that the film remains AFM slightly above $T_\text{tr}$.
In a cubic crystal, the free-energy difference of the two phases depends on $\tau$ only quadratically, via their different tetragonal shear stiffness~\cite{kim2016}, so that $\Delta\tau$ enters linearly only through the pre-existing distortion $\tau_0$.
For FeRh, we use $b\approx4.9$\,K\,\%$^{-2}$ as obtained from electric-field-induced substrate strain~\cite{cherifi2014,liu2016} after subtracting the volume term.
The volume and shape terms thus follow from material constants and the strain measured by UXRD.
In materials whose transition involves an anisotropic transformation strain, such as the dimerizing VO$_2$~\cite{wall2018} or charge-orbital ordered manganites~\cite{monti2026}, the shape couples linearly and may become dominant: static epitaxial strain shifts the transition of VO$_2$ from 341\,K to 300\,K or 369\,K, depending on whether the rutile $c$ axis is compressed or expanded~\cite{muraoka2002}.

Upon laser excitation, any out-of-plane lattice expansion is delayed by inertia: it can only build up as strain propagates through the film, which takes $t_l=L_\text{FeRh}/v_\mathrm{s}$ with the sound velocity $v_\mathrm{s}$ and the layer thickness $L_\text{FeRh}$~\cite{mattern2023a} [Fig.~\ref{fig:3}(c)].
Consequently, the FeRh layer remains compressed out-of-plane until its quasi-static thermal expansion is reached at $t_l\approx2.4$\,ps.
As most domains nucleate only after this compression has vanished, the acoustic contribution $\Delta T_\text{ac}$ predominantly comes from the out-of-plane expansion of the nucleating domains themselves.
A domain that nucleates at $t_\text{n}$ reaches its quasi-static strain $\eta_\mathrm{qs}=(1+\chi)\,\alpha_\mathrm{phase}$ only after $t_l$.
Until then, it is compressed relative to its quasi-static state, which acts as a transient pressure $\delta P_\mathrm{ac}(t)=B[\eta_\mathrm{qs}-\bar\eta_z(t)]$ and, by the same Clausius-Clapeyron argument as for $P_\mathrm{eff}$, raises its transition temperature by
\begin{equation}
  \Delta T_\mathrm{ac} = \frac{\partial T_\text{tr}}{\partial P}\,
  \big\langle\delta P_\mathrm{ac}\big\rangle_{t_\mathrm{c}} ,
  \label{eq:acoustic}
\end{equation}
averaged over the time $t_\mathrm{c}$ in which an emerging nucleus is stabilized into a domain.
If the temperature does not exceed this transiently elevated transition temperature during $t_\mathrm{c}$, the nucleus decays.
The magnitude of $\Delta T_\mathrm{ac}$ is set by the acoustic boundary condition [Fig.~\ref{fig:3}(d)]: the free surface of the bare film results in an overshoot to $1.6\,\eta_\mathrm{qs}$ at $t_l$, whereas in the capped film the domain has to compress the Pt layer, which suppresses the overshoot and keeps the domain compressed during the first picoseconds.
Assuming that the stabilization takes the round-trip time of the strain, $t_\mathrm{c}\approx2t_l\approx5$\,ps, yields $\Delta T_\mathrm{ac}\approx 3$\,K (bare) and $\approx 12$\,K (capped), which reproduces the difference between the two films (Table~\ref{tab:1}).
This time is the only assumption beyond material constants; it enters only the fluence-independent acoustic term, whereas the fluence-dependent volume and shape terms remain free of adjustable parameters.
\begin{table}[b]
\caption{Summary of the individual contributions to the total $\Delta T_\text{tr}$ for the different samples and fluences.}
\label{tab:1}
\setlength{\tabcolsep}{3.5pt}
\begin{ruledtabular}
\begin{tabular}{lcccc}
 sample, $F$ & volume & shape & acoustic & $\Delta T_\text{tr}$ \\
 (mJ\,cm$^{-2}$) & (K) & (K) & (K) & (K) \\ \hline
bare, 3    & 5.9  & 0.8 & $\approx 3$ & 10  \\
bare, 10   & 12.8 & 1.9 & $\approx 3$ & 18 \\
capped, 3  & 2.8  & 0.3 & $\approx 12$ & 15  \\
capped, 10 & 3.7  & 0.5 & $\approx 12$ & 16 \\
\end{tabular}
\end{ruledtabular}
\end{table}

Table~\ref{tab:1} summarizes the three contributions.
Applying the resulting $\Delta T_\text{tr}$ in Eqs.~\eqref{eq:VFM}--\eqref{eq:energy} yields the solid green lines in Fig.~\ref{fig:fig_2_results}, which reproduce the experiment.
The fluence dependence for the bare sample is a central signature of the effective pressure effect: because the pressure is generated by the laser heating itself, the elevation of $T_\text{tr}$ is not a fixed material property but is selected by the excitation.
Starting from low temperatures therefore requires disproportionately more energy to drive the transition.
In the capped film, in contrast, the fluence-independent acoustic term of $\Delta T_\text{ac}\approx$12\,K dominates over the volume and shape contributions.

In summary, the laser-induced phase transition in FeRh is stabilized by the heated phonon ensemble for both transition pathways, but at a transition temperature transiently elevated by up to 18\,K --- highlighting the importance of mechanical constraints for the energy landscape of ultrafast structural transformations.
This elevation follows quantitatively from the effective pressure that the transient lateral and out-of-plane clamping exerts on the laser-excited film and nucleating domains.
It corresponds to an energetic cost: at 10\,mJ\,cm$^{-2}$, the increase of $T_\mathrm{tr}$ corresponds to additional energies of $\approx6\times10^{7}$\,J\,m$^{-3}$ (bare) and $\approx1.7\times10^{8}$\,J\,m$^{-3}$ (capped), i.e., about 25\,\% and 75\,\% of the latent heat, so that the fast transition is less efficient than the thermal one.
The sign of this cost is not fixed.
If the clamped state favors the high-temperature phase, the effective pressure lowers the transition temperature and transiently makes the transition more efficient.
In VO$_2$, the sign should even depend on the film orientation: lateral clamping suppresses the expansion of an in-plane rutile $c$ axis, which lowers the transition temperature~\cite{muraoka2002}, whereas it enhances the expansion of an out-of-plane $c$ axis, which raises it.

As lateral clamping is inherent to pump-probe experiments on epitaxial thin films, laser excitation generally changes temperature and pressure simultaneously.
Seemingly non-equilibrium transitions may thus follow equilibrium thermodynamics once the pressure axis is included, a prerequisite for identifying genuinely hidden phases.
Conversely, tailoring this transient pressure via heterostructure design, film orientation or strain pulses from functional transducers~\cite{mattern2023b,pudell2026b} offers a route to deterministically control laser-induced phase transitions.

\section*{Acknowledgements}
M.M. and D.S. would like to thank the Leibniz Association for funding through the Leibniz Junior Research Group J134/2022.
M.M. and S.E.W. acknowledge support from Novo Nordisk Foundation (NNF23OC0084990)—Harnessing Dynamic Disorder for Efficient Material Control (HD-control).
J.A.A. and V.U. acknowledge Project no. \text{CZ.02.01.01/00/22\textunderscore008/0004594} (TERAFIT).
Access to the CEITEC Nano Research Infrastructure was supported by the Ministry of Education, Youth and Sports (MEYS) of the Czech Republic under the project CzechNanoLab (ID 90251).
We thank the Helmholtz-Zentrum Berlin f\"ur Materialien und Energie for the allocation of synchrotron radiation beamtime at XPP@KMC-3.

\section*{Data availability}
The data, analysis, and simulation scripts that support the findings of this article are openly available at~\cite{mattern2026zenodo}.
The data analysis utilizes the publicly available nx5d repository~\cite{nx5d,nx5d_docs} and its declarative parameter management concept spice~\cite{boariu2026spice}.

\bibliography{references.bib}

@article{ahn2022,
  title={{X-ray nanodiffraction imaging reveals distinct nanoscopic dynamics of an ultrafast phase transition}},
  author={Ahn, Youngjun and Cherukara, Mathew J and Cai, Zhonghou and Bartlein, Michael and Zhou, Tao and DiChiara, Anthony and Walko, Donald A and Holt, Martin and Fullerton, Eric E and Evans, Paul G and others},
  journal={{Proceedings of the National Academy of Sciences}},
  volume={119},
  number={19},
  pages={e2118597119},
  year={2022},
  publisher={National Academy of Sciences},
  doi={10.1073/pnas.2118597119}
}

@article{amano2024,
  title={{Propagation of insulator-to-metal transition driven by photoinduced strain waves in a Mott material}},
  author={Amano, Tatsuya and Babich, Danylo and Mandal, Ritwika and Guzman-Brambila, Julio and Volte, Alix and Trzop, Elzbieta and Servol, Marina and Pastor, Ernest and Alashoor, Maryam and Larsson, J{\"o}rgen and others},
  journal={{Nature Physics}},
  volume={20},
  number={11},
  pages={1778--1785},
  year={2024},
  publisher={Nature Publishing Group UK London},
  doi={10.1038/s41567-024-02628-4}
}

@article{arblaster2005,
  title={{The Thermodynamic Properties of Platinum}},
  volume={49},
  issn={0032-1400},
  doi={10.1595/147106705X54262},
  number={3},
  journal={{Platinum Metals Review}},
  author={Arblaster, J. W.},
  month=jul,
  year={2005},
  pages={141--149}
}

@article{arcangeletti2007,
  title   = {{Evidence of a pressure-induced metallization process in monoclinic VO$_2$}},
  author  = {Arcangeletti, E. and Baldassarre, L. and Di Castro, D. and Lupi, S. and Malavasi, L. and Marini, C. and Perucchi, A. and Postorino, P.},
  journal = {{Physical Review Letters}}, volume = {98}, number = {19}, pages = {196406}, year = {2007},
  doi     = {10.1103/PhysRevLett.98.196406}
}

@article{arregi2020,
  title={{Evolution of strain across the magnetostructural phase transition in epitaxial FeRh films on different substrates}},
  author={Arregi, Jon Ander and Caha, Ond{\v{r}}ej and Uhl{\'\i}{\v{r}}, Vojt{\v{e}}ch},
  journal={{Physical Review B}},
  volume={101},
  number={17},
  pages={174413},
  year={2020},
  publisher={APS},
  doi={10.1103/PhysRevB.101.174413}
}

@article{basov2017,
  title={{Towards properties on demand in quantum materials}},
  author={Basov, DN and Averitt, RD and Hsieh, D},
  journal={{Nature Materials}},
  volume={16},
  number={11},
  pages={1077--1088},
  year={2017},
  publisher={Nature Publishing Group UK London},
  doi={10.1038/nmat5017}
}

@article{boariu2026spice,
  author        = {Boariu, F. L. and R{\"o}ssle, M. and von Reppert, A. and Bargheer, M.},
  title         = {{Declarative Parameter Management for Automated Beamline Data Analysis: The Spice Concept}},
  journal       = {arXiv preprint arXiv:2611.37987},
  year          = {2026},
  eprint        = {2611.37987},
  archivePrefix = {arXiv},
  url           = {https://arxiv.org/abs/2611.37987}
}

@article{cherifi2014,
  title={{Electric-field control of magnetic order above room temperature}},
  author={Cherifi, RO and Ivanovskaya, V and Phillips, LC and Zobelli, A and Infante, IC and Jacquet, E and Garcia, V and Fusil, S and Briddon, PR and Guiblin, N and others},
  journal={{Nature Materials}},
  volume={13},
  number={4},
  pages={345--351},
  year={2014},
  publisher={Nature Publishing Group UK London},
  doi={10.1038/nmat3870}
}

@article{cooke2012,
  title={{Thermodynamic measurements of Fe-Rh alloys}},
  author={Cooke, David W and Hellman, F and Baldasseroni, C and Bordel, C and Moyerman, S and Fullerton, EE},
  journal={{Physical Review Letters}},
  volume={109},
  number={25},
  pages={255901},
  year={2012},
  publisher={APS},
  doi={10.1103/PhysRevLett.109.255901}
}

@article{dagotto2005,
  title={{Complexity in strongly correlated electronic systems}},
  author={Dagotto, Elbio},
  journal={{Science}},
  volume={309},
  number={5732},
  pages={257--262},
  year={2005},
  publisher={American Association for the Advancement of Science},
  doi={10.1126/science.1107559}
}

@article{fausti2011,
  title={{Light-induced superconductivity in a stripe-ordered cuprate}},
  author={Fausti, Daniele and Tobey, RI and Dean, Nicky and Kaiser, Stefan and Dienst, A and Hoffmann, Matthias C and Pyon, S and Takayama, T and Takagi, H and Cavalleri, Andrea},
  journal={{Science}},
  volume={331},
  number={6014},
  pages={189--191},
  year={2011},
  publisher={American Association for the Advancement of Science},
  doi={10.1126/science.1197294}
}

@article{forst2015,
  title={{Spatially resolved ultrafast magnetic dynamics initiated at a complex oxide heterointerface}},
  author={F{\"o}rst, Michael and Caviglia, AD and Scherwitzl, Raoul and Mankowsky, Roman and Zubko, Pavlo and Khanna, Vikaran and Bromberger, Hubertus and Wilkins, SB and Chuang, Y-D and Lee, WS and others},
  journal={{Nature Materials}},
  volume={14},
  number={9},
  pages={883--888},
  year={2015},
  publisher={Nature Publishing Group UK London},
  doi={10.1038/nmat4341}
}

@article{gray2012,
  title={{Electronic structure changes across the metamagnetic transition in FeRh via hard X-ray photoemission}},
  author={Gray, AX and Cooke, DW and Kr{\"u}ger, Peter and Bordel, C and Kaiser, AM and Moyerman, S and Fullerton, EE and Ueda, S and Yamashita, Y and Gloskovskii, A and others},
  journal={{Physical Review Letters}},
  volume={108},
  number={25},
  pages={257208},
  year={2012},
  publisher={APS},
  doi={10.1103/PhysRevLett.108.257208}
}

@article{haeni2004,
  title={{Room-temperature ferroelectricity in strained SrTiO$_3$}},
  author={Haeni, JH and Irvin, Patrick and Chang, W and Uecker, Reinhard and Reiche, P and Li, YL and Choudhury, Shak and Tian, Wei and Hawley, ME and Craigo, B and others},
  journal={{Nature}},
  volume={430},
  number={7001},
  pages={758--761},
  year={2004},
  publisher={Nature Publishing Group UK London},
  doi={10.1038/nature02773}
}

@article{he2010,
  title={{Control of octahedral tilts and magnetic properties of perovskite oxide heterostructures by substrate symmetry}},
  author={He, Jun and Borisevich, Albina and Kalinin, Sergei V and Pennycook, Stephen J and Pantelides, Sokrates T},
  journal={{Physical Review Letters}},
  volume={105},
  number={22},
  pages={227203},
  year={2010},
  publisher={APS},
  doi={10.1103/PhysRevLett.105.227203}
}

@article{ichikawa2011,
  title={{Transient photoinduced `hidden' phase in a manganite}},
  author={Ichikawa, Hirohiko and Nozawa, Shunsuke and Sato, Tokushi and Tomita, Ayana and Ichiyanagi, Kouhei and Chollet, Matthieu and Guerin, Laurent and Dean, Nicky and Cavalleri, Andrea and Adachi, Shin-ichi and others},
  journal={{Nature Materials}},
  volume={10},
  number={2},
  pages={101--105},
  year={2011},
  publisher={Nature Publishing Group UK London},
  doi={10.1038/nmat2929}
}

@article{johnson2024,
  title={{All-optical seeding of a light-induced phase transition with correlated disorder}},
  author={Johnson, Allan S and Pastor, Ernest and Batlle-Porro, Sergi and Benzidi, Hind and Katayama, Tetsuo and de la Pe{\~n}a Mu{\~n}oz, Gilberto A and Krapivin, Viktor and Kim, Sunam and L{\'o}pez, N{\'u}ria and Trigo, Mariano and others},
  journal={{Nature Physics}},
  volume={20},
  number={6},
  pages={970--975},
  year={2024},
  publisher={Nature Publishing Group UK London},
  doi={10.1038/s41567-024-02474-4}
}

@article{kim2016,
  title={{Revealing the hidden structural phases of FeRh}},
  author={Kim, Jinwoong and Ramesh, R and Kioussis, Nicholas},
  journal={{Physical Review B}},
  volume={94},
  number={18},
  pages={180407},
  year={2016},
  publisher={APS},
  doi={10.1103/PhysRevB.94.180407}
}

@article{kogar2020,
  title={{Light-induced charge density wave in LaTe$_3$}},
  author={Kogar, Anshul and Zong, Alfred and Dolgirev, Pavel E and Shen, Xiaozhe and Straquadine, Joshua and Bie, Ya-Qing and Wang, Xirui and Rohwer, Timm and Tung, I-Cheng and Yang, Yafang and others},
  journal={{Nature Physics}},
  volume={16},
  number={2},
  pages={159--163},
  year={2020},
  publisher={Nature Publishing Group UK London},
  doi={10.1038/s41567-019-0705-3}
}

@article{lee2010,
  title={{A strong ferroelectric ferromagnet created by means of spin--lattice coupling}},
  author={Lee, June Hyuk and Fang, Lei and Vlahos, Eftihia and Ke, Xianglin and Jung, Young Woo and Kourkoutis, Lena Fitting and Kim, Jong-Woo and Ryan, Philip J and Heeg, Tassilo and Roeckerath, Martin and others},
  journal={{Nature}},
  volume={466},
  number={7309},
  pages={954--958},
  year={2010},
  publisher={Nature Publishing Group UK London},
  doi={10.1038/nature09331}
}

@article{li2022,
  title={{Ultrafast kinetics of the antiferromagnetic-ferromagnetic phase transition in FeRh}},
  author={Li, G and Medapalli, R and Mentink, JH and Mikhaylovskiy, RV and Blank, TGH and Patel, SKK and Zvezdin, AK and Rasing, Th and Fullerton, EE and Kimel, AV},
  journal={{Nature Communications}},
  volume={13},
  number={1},
  pages={2998},
  year={2022},
  publisher={Nature Publishing Group UK London},
  doi={10.1038/s41467-022-30591-2}
}

@article{liu2016,
  title={{Full Electroresistance Modulation in a Mixed-Phase Metallic Alloy}},
  author={Liu, Z. Q. and Li, L. and Gai, Z. and Clarkson, J. D. and Hsu, S. L. and Wong, A. T. and Fan, L. S. and Lin, M.-W. and Rouleau, C. M. and Ward, T. Z. and Lee, H. N. and Sefat, A. S. and Christen, H. M. and Ramesh, R.},
  journal={{Physical Review Letters}},
  volume={116},
  number={9},
  pages={097203},
  year={2016},
  month=mar,
  publisher={American Physical Society},
  doi={10.1103/PhysRevLett.116.097203}
}

@article{maklar2023,
  title={{Coherent light control of a metastable hidden state}},
  author={Maklar, Julian and Sarkar, Jit and Dong, Shuo and Gerasimenko, Yaroslav A and Pincelli, Tommaso and Beaulieu, Samuel and Kirchmann, Patrick S and Sobota, Jonathan A and Yang, Shuolong and Leuenberger, Dominik and others},
  journal={{Science Advances}},
  volume={9},
  number={47},
  pages={eadi4661},
  year={2023},
  publisher={American Association for the Advancement of Science},
  doi={10.1126/sciadv.adi4661}
}

@article{mariager2012,
  title={{Structural and magnetic dynamics of a laser induced phase transition in FeRh}},
  author={Mariager, Simon Oddsson and Pressacco, F and Ingold, G and Caviezel, A and M{\"o}hr-Vorobeva, E and Beaud, P and Johnson, SL and Milne, CJ and Mancini, E and Moyerman, S and others},
  journal={{Physical Review Letters}},
  volume={108},
  number={8},
  pages={087201},
  year={2012},
  publisher={APS},
  doi={10.1103/PhysRevLett.108.087201}
}

@article{mattern2023a,
  title={{Concepts and use cases for picosecond ultrasonics with x-rays}},
  author={Mattern, Maximilian and von Reppert, Alexander and Zeuschner, Steffen Peer and Herzog, Marc and Pudell, Jan-Etienne and Bargheer, Matias},
  journal={{Photoacoustics}},
  volume={31},
  pages={100503},
  year={2023},
  publisher={Elsevier},
  doi={10.1016/j.pacs.2023.100503}
}

@article{mattern2023b,
  title={{Towards shaping picosecond strain pulses via magnetostrictive transducers}},
  author={Mattern, Maximilian and Pudell, Jan-Etienne and Dumesnil, Karine and von Reppert, Alexander and Bargheer, Matias},
  journal={{Photoacoustics}},
  volume={30},
  pages={100463},
  year={2023},
  publisher={Elsevier},
  doi={10.1016/j.pacs.2023.100463}
}

@article{mattern2024a,
  title={{Accelerating the Laser-Induced Phase Transition in Nanostructured FeRh via Plasmonic Absorption}},
  author={Mattern, Maximilian and Pudell, J-E and Arregi, Jon Ander and Zl{\'a}mal, Jakub and Kalousek, Radek and Uhl{\'\i}{\v{r}}, Vojt{\v{e}}ch and R{\"o}ssle, Matthias and Bargheer, Matias},
  journal={{Advanced Functional Materials}},
  volume={34},
  number={32},
  pages={2313014},
  year={2024},
  publisher={Wiley Online Library},
  doi={10.1002/adfm.202313014}
}

@article{mattern2025,
  title={{Non-thermal electrons open the non-equilibrium pathway of the phase transition in FeRh}},
  author={Mattern, Maximilian and Zeuschner, Steffen Peer and R{\"o}ssle, Matthias and Arregi, Jon Ander and Uhl{\'\i}{\v{r}}, Vojt{\v{e}}ch and Bargheer, Matias},
  journal={{Communications Physics}},
  volume={8},
  number={1},
  pages={140},
  year={2025},
  publisher={Nature Publishing Group UK London},
  doi={10.1038/s42005-025-02066-5}
}

@article{mattern2024b,
  title={{Speed limits of the laser-induced phase transition in FeRh}},
  author={Mattern, Maximilian and Jarecki, Jasmin and Arregi, Jon Ander and Uhl{\'\i}{\v{r}}, Vojt{\v{e}}ch and R{\"o}ssle, Matthias and Bargheer, Matias},
  journal={{APL Materials}},
  volume={12},
  number={5},
  pages={051124},
  year={2024},
  publisher={AIP Publishing},
  doi={10.1063/5.0206095}
}

@article{mattern2026,
  title={{Ultrafast X-ray sonography reveals the spatial heterogeneity of the laser-induced magneto-structural phase transition in FeRh}},
  author={Mattern, Maximilian and Rodriguez-Fernandez, Angel and Shayduk, Roman and Arregi, Jon Ander and Uhl{\'\i}{\v{r}}, Vojt{\v{e}}ch and Boesenberg, Ulrike and Hallmann, J{\"o}rg and Jo, Wonhyuk and Leonau, Aliaksandr and Rysov, Rustam and Wrigley, James and Zozulya, Alexey and Eisebitt, Stefan and Madsen, Anders and Schick, Daniel and Pudell, Jan-Etienne},
  journal={{Communications Materials}},
  volume={7},
  number={1},
  pages={261},
  year={2026},
  month=oct,
  doi={10.1038/s43246-026-01378-5}
}

@misc{mattern2026zenodo,
title        = {{Data, analysis, and simulation scripts for: Laser excitation introduces an effective pressure: transient mechanical constraints elevate the transition temperature of FeRh}},
  year         = {2026},
  publisher    = {Zenodo},
  doi          = {10.5281/zenodo.25082260},
  url          = {https://doi.org/10.5281/zenodo.25082260}
}

@article{merboldt2025,
  title={{Observation of Floquet states in graphene}},
  author={Merboldt, Marco and Sch{\"u}ler, Michael and Schmitt, David and Bange, Jan Philipp and Bennecke, Wiebke and Gadge, Karun and Pierz, Klaus and Schumacher, Hans Werner and Momeni, Davood and Steil, Daniel and others},
  journal={{Nature Physics}},
  volume={21},
  number={7},
  pages={1093--1099},
  year={2025},
  publisher={Nature Publishing Group UK London},
  doi={10.1038/s41567-025-02889-7}
}

@article{monti2026,
  title={{Ultrafast surface melting of orbital order in La$_{0.5}$Sr$_{1.5}$MnO$_4$}},
  author={Monti, Maurizio and Siddiqui, Khalid M and Perez-Salinas, Daniel and Agarwal, Naman and Bremholm, Martin and Li, Xiang and Prabhakaran, Dharmalingam and Liu, Xin and Babich, Danylo and Sander, Mathias and others},
  journal={{Nature Materials}},
  volume={25},
  number={1},
  pages={58--64},
  year={2026},
  publisher={Nature Publishing Group UK London},
  doi={10.1038/s41563-025-02379-4}
}

@article{muraoka2002,
  title={{Metal--insulator transition of VO$_2$ thin films grown on TiO$_2$ (001) and (110) substrates}},
  author={Muraoka, Yuji and Hiroi, Z},
  journal={{Applied Physics Letters}},
  volume={80},
  number={4},
  pages={583--585},
  year={2002},
  publisher={American Institute of Physics},
  doi={10.1063/1.1446215}
}

@misc{nx5d,
  author = {Boariu, F. L.},
  title  = {{Nx5d}},
  year   = {2026},
  url    = {https://gitlab.com/kmc3-xpp/nx5d}
}

@misc{nx5d_docs,
  author = {Boariu, F. L.},
  title  = {{Nx5d Documentation}},
  year   = {2026},
  url    = {https://nx5d.readthedocs.io/en/latest/}
}

@article{park2026,
  title={{A Hidden Photoinduced Phase-Transition Pathway in Strain-Engineered VO$_2$}},
  author={Park, Soon Hee and Park, Jaeku and Kim, Hyeong-Do and Choi, Songhee and Lee, Shinbuhm and Kim, Jong-Woo and Cho, Byeong-Gwan and Koo, Tae-Young and Eom, Intae and Kim, Minseok and others},
  journal={{Advanced Materials}},
  volume={38},
  number={12},
  pages={e17123},
  year={2026},
  publisher={Wiley Online Library},
  doi={10.1002/adma.202517123}
}

@article{pressacco2016,
  title={{Stable room-temperature ferromagnetic phase at the FeRh(100) surface}},
  author={Pressacco, Federico and Uhl{\'\i}{\v{r}}, Vojt{\v{e}}ch and Gatti, Matteo and Bendounan, Azzedine and Fullerton, Eric E and Sirotti, Fausto},
  journal={{Scientific Reports}},
  volume={6},
  number={1},
  pages={22383},
  year={2016},
  publisher={Nature Publishing Group UK London},
  doi={10.1038/srep22383}
}

@article{pressacco2021,
  title={{Subpicosecond metamagnetic phase transition in FeRh driven by non-equilibrium electron dynamics}},
  author={Pressacco, Federico and Sangalli, Davide and Uhl{\'\i}{\v{r}}, Vojt{\v{e}}ch and Kutnyakhov, Dmytro and Arregi, Jon Ander and Agustsson, Steinn Ymir and Brenner, G{\"u}nter and Redlin, Harald and Heber, Michael and Vasilyev, Dmitry and others},
  journal={{Nature Communications}},
  volume={12},
  number={1},
  pages={5088},
  year={2021},
  publisher={Nature Publishing Group UK London},
  doi={10.1038/s41467-021-25347-3}
}

@article{pudell2026,
  title={{Ultrafast x-ray thermometry: Contrasting strain and Debye-Waller effects in platinum thin films}},
  author={Pudell, J.-E. and Mattern, M. and Baltrusch, F. and Boariu, F. L. and Kronseder, M. and Shayduk, R. and Madsen, A. and R{\"o}ssle, M. and Bargheer, M. and Schick, D. and von Reppert, A.},
  journal={{Physical Review B}},
  volume={113},
  number={22},
  pages={L220301},
  year={2026},
  month=jun,
  publisher={American Physical Society},
  doi={10.1103/x46h-3kdb}
}

@article{pudell2026b,
  title={{Electron pressure drives THz phonons in metal--metal superlattices}},
  author={Pudell, Jan-Etienne and Mattern, Maximilian and Herzog, Marc and von Reppert, Alexander and Singh, Chandan K and Schick, Daniel and Hehn, Michel and Boesenberg, Ulrike and Rodriguez-Fernandez, Angel and Shayduk, Roman and others},
  journal={{Nature Communications}},
  volume={17},
  number={1},
  pages={5308},
  year={2026},
  publisher={Nature Publishing Group},
  doi={10.1038/s41467-026-73927-y}
}

@article{rossle2021,
  title={{The time-resolved hard X-ray diffraction endstation KMC-3 XPP at BESSY II}},
  author={R{\"o}ssle, Matthias and Leitenberger, Wolfram and Reinhardt, Matthias and Ko{\c{c}}, Azize and Pudell, Jan and Kwamen, Christelle and Bargheer, Matias},
  journal={{Journal of Synchrotron Radiation}},
  volume={28},
  number={3},
  pages={948--960},
  year={2021},
  doi={10.1107/S1600577521002484}
}

@article{schick2014,
  title={{Ultrafast lattice response of photoexcited thin films studied by X-ray diffraction}},
  author={Schick, Daniel and Herzog, Marc and Bojahr, Andr{\'e} and Leitenberger, Wolfram and Hertwig, Andreas and Shayduk, Roman and Bargheer, Matias},
  journal={{Structural Dynamics}},
  volume={1},
  number={6},
  pages={064501},
  year={2014},
  issn={2329-7778},
  doi={10.1063/1.4901228}
}

@article{schick2021,
  title={{udkm1Dsim -- a Python toolbox for simulating 1D ultrafast dynamics in condensed matter}},
  author={Schick, Daniel},
  journal={{Computer Physics Communications}},
  volume={266},
  pages={108031},
  year={2021},
  issn={0010-4655},
  doi={10.1016/j.cpc.2021.108031}
}

@article{stamm2008,
  title={{Antiferromagnetic-ferromagnetic phase transition in FeRh probed by x-ray magnetic circular dichroism}},
  author={Stamm, C and Thiele, J-U and Kachel, T and Radu, I and Ramm, P and Kosuth, M and Min{\'a}r, J and Ebert, H and D{\"u}rr, HA and Eberhardt, W and others},
  journal={{Physical Review B}},
  volume={77},
  number={18},
  pages={184401},
  year={2008},
  publisher={APS},
  doi={10.1103/PhysRevB.77.184401}
}

@article{torre2021,
  title={{Colloquium: Nonthermal pathways to ultrafast control in quantum materials}},
  author={de la Torre, Alberto and Kennes, Dante M and Claassen, Martin and Gerber, Simon and McIver, James W and Sentef, Michael A},
  journal={{Reviews of Modern Physics}},
  volume={93},
  number={4},
  pages={041002},
  year={2021},
  publisher={APS},
  doi={10.1103/RevModPhys.93.041002}
}

@article{truc2024,
  title={{Ultrafast generation of hidden phases via energy-tuned electronic photoexcitation in magnetite}},
  author={Truc, Beno{\^\i}t and Usai, Paolo and Pennacchio, Francesco and Berruto, Gabriele and Claude, R{\'e}mi and Madan, Ivan and Sala, V and LaGrange, Thomas and Vanacore, GM and Benhabib, Siham and others},
  journal={{Proceedings of the National Academy of Sciences}},
  volume={121},
  number={26},
  pages={e2316438121},
  year={2024},
  publisher={National Academy of Sciences},
  doi={10.1073/pnas.2316438121}
}

@article{vinokurova1976,
  title={{Pressure effects on magnetic phase transitions in FeRh and FeRhIr alloys}},
  author={Vinokurova, LI and Vlasov, AV and Pardavi-Horv{\'a}th, M},
  journal={{physica status solidi (b)}},
  volume={78},
  number={1},
  pages={353--357},
  year={1976},
  publisher={Wiley Online Library},
  doi={10.1002/pssb.2220780136}
}

@article{wall2018,
  title={{Ultrafast disordering of vanadium dimers in photoexcited VO$_2$}},
  author={Wall, Simon and Yang, Shan and Vidas, Luciana and Chollet, Matthieu and Glownia, James M and Kozina, Michael and Katayama, Tetsuo and Henighan, Thomas and Jiang, Mason and Miller, Timothy A and others},
  journal={{Science}},
  volume={362},
  number={6414},
  pages={572--576},
  year={2018},
  publisher={American Association for the Advancement of Science},
  doi={10.1126/science.aau3873}
}

@article{wang2026,
  title={{Observation of Floquet-induced gap in graphene}},
  author={Wang, Fei and Cai, Xuanxi and Tang, Xiao and Lu, Jinxi and Chen, Wanying and Sheng, Tianshuang and Feng, Runfa and Zhong, Haoyuan and Zhang, Hongyun and Yu, Pu and others},
  journal={{Nature Materials}},
  volume={25},
  number={7},
  pages={1140--1145},
  year={2026},
  publisher={Nature Publishing Group UK London},
  doi={10.1038/s41563-026-02549-y}
}

@article{white1966,
  title={{Gr{\"u}neisen parameter of magnesium oxide}},
  author={White, GK and Anderson, OL},
  journal={{Journal of Applied Physics}},
  volume={37},
  number={1},
  pages={430--432},
  year={1966},
  publisher={American Institute of Physics},
  doi={10.1063/1.1707854}
}

@article{zeng2025,
  title={{Photo-induced chirality in a nonchiral crystal}},
  author={Zeng, Z and F{\"o}rst, M and Fechner, M and Buzzi, M and Amuah, EB and Putzke, C and Moll, PJW and Prabhakaran, D and Radaelli, PG and Cavalleri, A},
  journal={{Science}},
  volume={387},
  number={6732},
  pages={431--436},
  year={2025},
  publisher={American Association for the Advancement of Science},
  doi={10.1126/science.adr4713}
}

@article{zhang2016,
  title={{Cooperative photoinduced metastable phase control in strained manganite films}},
  author={Zhang, Jingdi and Tan, Xuelian and Liu, Mengkun and Teitelbaum, Samuel W and Post, Kirk W and Jin, Feng and Nelson, Keith A and Basov, DN and Wu, Wenbin and Averitt, Richard D},
  journal={{Nature Materials}},
  volume={15},
  number={9},
  pages={956--960},
  year={2016},
  publisher={Nature Publishing Group UK London},
  doi={10.1038/nmat4695}
}

@article{zsoldos1967,
  title={{Lattice Parameter Change of FeRh Alloys due to Antiferromagnetic-Ferromagnetic Transformation}},
  author={Zsoldos, L},
  journal={{physica status solidi (b)}},
  volume={20},
  number={1},
  pages={K25--K28},
  year={1967},
  publisher={Wiley Online Library},
  doi={10.1002/pssb.19670200148}
}
\end{document}